\documentclass[11pt,a4paper]{article}

\usepackage[british]{babel}
\usepackage[margin=1in]{geometry}

\usepackage{amsmath,amssymb,amsthm}
\usepackage{mathtools}
\usepackage{booktabs}
\usepackage{makecell}
\usepackage{microtype}
\usepackage{graphicx}
\usepackage{tikz}
\usepackage{tikz-cd}
\usepackage{authblk}
\usepackage[hidelinks]{hyperref}
\usepackage[nameinlink,noabbrev]{cleveref}

\theoremstyle{plain}
\newtheorem{theorem}{Theorem}[section]
\newtheorem{lemma}[theorem]{Lemma}

\theoremstyle{definition}
\newtheorem{definition}[theorem]{Definition}

\DeclareMathOperator{\Dgm}{Dgm}

\DeclareMathOperator{\im}{im}
\DeclareMathOperator{\coker}{coker}

\DeclareMathOperator{\Del}{Del}
\DeclareMathOperator{\Alf}{Alf}
\DeclareMathOperator{\Rad}{Rad}
\DeclareMathOperator{\dom}{dom}

\newcommand{\Rbb}{\mathbb{R}}

\newcommand{\R}{\mathbb{R}}
\newcommand{\F}{\mathbb{F}}

\title{On the Value of Chromatic Information in Persistent Homology}

\author[1]{Juyoung Cho}
\author[1]{Woojin Kim}
\author[2]{Hanjin Tak}

\affil[1]{Department of Mathematical Sciences, KAIST, South Korea}
\affil[2]{School of Computing, KAIST, South Korea}

\date{}

\begin{document}
\maketitle

\begin{abstract}
Persistent homology, a central concept in topological data analysis (TDA), provides tools for extracting topological structure from point-cloud data. However, standard constructions in persistent homology largely ignore how different classes or colors of points in a point cloud are arranged relative to one another. This limitation has motivated the development of \emph{chromatic} persistent homology, within which the \emph{six-pack of persistence diagrams} or simply the \emph{six-pack} has recently been proposed. 
However, whether the inter-color mingling information captured by the six-pack actually improves performance on practical data-analysis tasks beyond what is achieved using classical persistent homology has not yet been systematically investigated. 
This is the first work to systematically evaluate this question. Namely, this work provides broad empirical evidence that the six-pack can outperform classical persistent homology summaries in data-analysis tasks, including classification, regression, and ranking, on both synthetic and real-world datasets, with the observed improvements supported by statistical significance tests. 
One of our experiments is to reproduce an experiment that appears from the existing literature, which uses classical persistent homology for bi-chromatic point clouds, and compare the results with those obtained using the six-pack, while keeping all other experimental settings fixed.

All code for our experiments is available at \href{https://github.com/hjxarchive/On-the-Value-of-Chromatic-Information-in-Persistent-Homology}{\textcolor{blue}{this GitHub repository}}.

\medskip
\noindent\textbf{Keywords: }Chromatic topological data analysis; Six-pack; Chromatic alpha complexes; Persistent homology; Persistence diagrams.
\end{abstract}

\section{Introduction}
\label{sec:intro}

Topological data analysis (TDA) provides mathematical tools for studying the topological structure of data, typically given as point clouds. One of the central tools of TDA is \emph{persistent homology}, which tracks how topological features, such as connected components, loops, and voids, appear and disappear as a scale parameter increases. These features are summarized in a \emph{persistence diagram}, which is stable under small perturbations of the point cloud~\cite{chazal2009gromov,cohen2007stability}. 

However, in many applications, point-cloud data consists of points of different types. By assigning a color to each type, we  obtain \emph{chromatic point clouds} or \emph{chromatic patterns}.

 For example, in molecular data, the atoms in a molecule can be colored by element~\cite{ramakrishnan2014qm9}. Atoms in a protein-ligand or protein-protein complex can be colored according to the molecule to which they belong \cite{dockgroundset1, wang2004pdbbind}. In human action data, the skeletal joints of two interacting people can be colored by person~\cite{ntu, sbu}. In cardiac imaging data, points sampled from the heart can be colored by anatomical compartment~\cite{bernard2018acdc}.
These are just a few examples illustrating that developing persistent-homology-based invariants for the analysis of chromatic patterns is a natural direction of research, as pursued in~ \cite{chromatic_alpha,fu2025persistent,stolz2024relational,wagner2026mixup};
see also the survey \cite{cultrera2024chromaticTDA}. We refer broadly to this line of research as \emph{chromatic persistent homology}.

Within chromatic persistent homology, the \emph{six-pack} was introduced in~\cite{chromatic_alpha}. The six-pack of an inclusion of simplicial filtrations $L\hookrightarrow K$ is defined as the collection of the domain, codomain, image, kernel, cokernel, and relative persistence diagrams associated with the inclusion. For a chromatic point cloud, $K$ is typically a geometric simplicial filtration on the entire point cloud, while $L$ is the corresponding subfiltration on the points of a specific color.
In comparison to other constructions in chromatic persistent homology, the six-pack has been studied particularly extensively in several recent works~\cite{chromatic_alpha,draganov2025expected,draganov2025gromov,natarajan2024morse}, including work on its stability under perturbations of the input chromatic datasets. However, to the best of our knowledge, the six-pack in its entirety has not yet been used in data-analysis settings, either on synthetic or real-world datasets, although some of its constituent diagrams have been used.
This contrasts with \emph{mixup barcodes}~\cite{wagner2026mixup},  \emph{relational persistent homology}~\cite{stolz2024relational}, and \emph{labeled persistent homology}~\cite{fu2025persistent}, for which empirical or proof-of-concept studies have been carried out (see \hyperref[sec:related]{\textbf{Other related works}} below).

Before adopting the six-pack in practice, it is important to examine whether the inter-color mingling information the six-pack captures actually leads to improved performance across a range of tasks. This is a nontrivial question: a finer invariant does not necessarily guarantee improved performance. A simpler invariant may already suffice, while the additional inter-color mingling information may even act as noise. This leads us to the following question.

\begin{quote}
\textbf{Question.} For chromatic datasets, does the inter-color mingling information captured by the six-pack indeed improve performance on data-analysis tasks beyond that achieved using only information available from ordinary persistent homology?
\end{quote}

To address this question, we compare, on various data-analysis tasks, the performance of two different summaries of a chromatic pattern $\chi$: the six-pack $SP_\chi$ and its ordinary persistent homology subcollection $B_\chi$, formed by retaining only the domain and codomain diagrams of $SP_\chi$.
Thus, $SP_\chi$ captures all-color and per-color structures of $\chi$ together with information about inter-color mingling, whereas $B_\chi$ retains only the all-color and per-color information.
We make this comparison on several benchmarks, each consisting of a dataset of chromatic patterns together with a given task, such as classification, regression, or ranking. 

\begin{figure}[p]
\centering
\includegraphics[width=\linewidth]{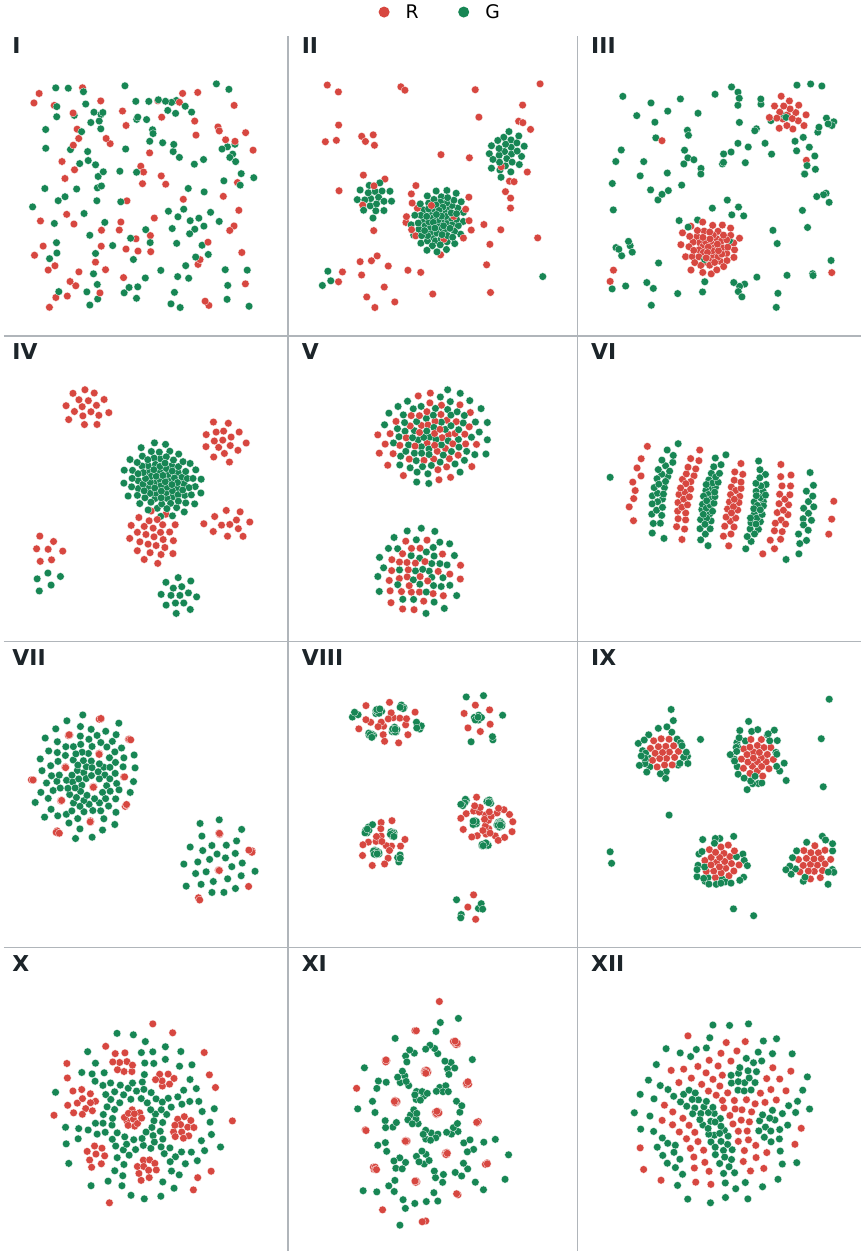}
\caption{Examples from the twelve Bi-512 morphological classes, numbered I--XII.}
\label{fig:bi512-all-classes}
\end{figure}

Among these benchmarks, we provide a particularly in-depth analysis of one that we call \emph{Bi-512}, which consists of synthetic bi-chromatic patterns generated using the agent-based model of~\cite{bhaskar2023}. We focus on this benchmark because it was previously analyzed using ordinary persistent homology in \cite{bhaskar2023}.
This agent-based model was developed to study how cells of different types form tissue patterns under varying cell-cell adhesion.
Depending on the adhesion parameters within and between the types, the model produces diverse chromatic patterns,
including stripes that are reminiscent of zebrafish skin patterns~\cite{bhaskar2023,volkening2020linking}; see
\Cref{fig:bi512-all-classes}.
Varying each of the three adhesion parameters (within each of the two cell types and between them) over eight values yields $512=8\times 8\times 8$ parameter settings. In \cite{bhaskar2023}, the chromatic patterns simulated by the model across the 512 parameter settings are assigned, by manual inspection, to twelve morphological classes. 
The authors classify those chromatic patterns $\chi$ using $B_\chi$, with its diagrams vectorized as persistence images. We adopt their experimental setup and compare the classification performance obtained using \(SP_\chi\) and \(B_\chi\).

\emph{Throughout the paper, we will often use the notation $SP_\chi$ and $B_\chi$ without explicitly specifying the chromatic pattern $\chi$.}

\paragraph{Our contributions.}\label{sec:contributions}
We show that the answer to \textbf{Question} is positive.
First, in \Cref{sec:results-synthetic}, we observe on Bi-512 a statistically significant improvement in classification performance under two classification methods: a standard random-forest method and, separately, the hierarchical clustering-based method used in~\cite{bhaskar2023}.
In \Cref{sec:results-classwise}, we then closely investigate the source of this performance improvement through a per-class error analysis.

We note that all of the aforementioned experiments involve nontrivial choices, such as vectorization, classification, and  dimension-reduction methods.
To eliminate the effects of such choices, in \Cref{sec:results-geometry}, we  compare how well the bottleneck distances between the diagrams in $B_\chi$ and $SP_\chi$ across patterns $\chi$ in Bi-512 distinguish the twelve morphological classes of Bi-512.
We find that using $SP_\chi$ achieves better separation of these classes than using $B_\chi$ according to three widely used class separability measures, with statistical significance confirmed for all three.
This corroborates the conclusion that the performance improvement observed in the earlier experiments indeed stems from the greater discriminative power of $SP_\chi$ relative to $B_\chi$, rather than from methodological choices in the downstream pipeline.

In \Cref{sec:results-realworld}, we finally carry out experiments on real-world benchmarks and find that the advantage of using $SP_\chi$ over $B_{\chi}$ observed on Bi-512 persists across all six benchmarks and is statistically significant on four of them.

\paragraph{Other related works.}
\label{sec:related}

Several theoretical properties and the computation of the six-pack have been studied in recent work, including its stability~\cite{draganov2025gromov}, the expected $\ell^1$-norms of its diagrams for random chromatic patterns~\cite{draganov2025expected}, and its efficient computation~\cite{natarajan2024morse}.
Some constituent diagrams of the six-pack have been used in practice. For example, the authors of~\cite{natarajan2026topology} used three or four of the six diagrams in the six-pack to analyze the spatial arrangement of multiple cell types in simulated and real tumor tissue.

Other constructions in chromatic persistent homology include the \emph{mixup barcode}~\cite{wagner2026mixup}, \emph{relational persistent homology}~\cite{stolz2024relational}, and \emph{labeled persistent homology}~\cite{fu2025persistent}:

\begin{itemize}
    \item The mixup barcode of an inclusion of simplicial filtrations $L\hookrightarrow K$ is constructed from a matching between the persistence diagram of $L$ and the image persistence diagram associated with $L\hookrightarrow K$. The authors of~\cite{wagner2026mixup} used mixup barcodes to quantify class disentanglement in neural network embeddings. The authors of~\cite{yadav2025missing} applied mixup barcodes to document embeddings to investigate the conceptual novelty of scientific publications. The authors of~\cite{sharma2026mixup} used them for topology-aware financial decision making.
    \item Relational persistent homology uses the proximities between points of different classes to build Dowker and witness filtrations. The authors of~\cite{stolz2024relational} demonstrated its use on simulated tumor microenvironment data, where Dowker features of three cell types achieved higher classification accuracy than Vietoris-Rips features of two of them. 
The authors of~\cite{yoon2024deciphering} used Dowker features to quantify the spatial segregation of cancer and immune cells in lung adenocarcinoma tissue.
    \item Labeled persistent homology is a multiparameter persistence module indexed by scales and subsets of the colors. To each scale and each subset, it assigns the homology of the Vietoris-Rips complex at that scale on the points with colors in that subset. To summarize this module, the authors of~\cite{fu2025persistent} generalized persistence landscapes~\cite{bubenik2015statistical} to \emph{labeled persistence landscapes}.
As a proof of concept, they used the difference between the labeled and ordinary persistence landscapes to quantify how entangled digit classes in MNIST when represented as point clouds in a Euclidean space.
\end{itemize}

\paragraph{Organization.}
\Cref{sec:prelim} reviews the basics of (chromatic) persistent homology.
\Cref{sec:results} presents our experimental results, as outlined in \textbf{Our contributions}.  
\Cref{sec:conclusion} presents the conclusions of the paper. In the Appendix, we provide details of the experiments.

\paragraph{Acknowledgements.} This research was supported by the National Research Foundation of Korea (NRF) grants funded by the Korea government (MSIT and MOE) (RS-2025-00515946 and RS-2025-25397599). 
AI-assisted tools were used for editorial support in the preparation of this manuscript, including wording suggestions, proofreading, and checking the consistency of the exposition. They were also used for code completion in the implementation of our experiments.

\section{Preliminaries}
\label{sec:prelim}

The goal of this section is to review the basics of (chromatic) persistent homology, including the notions of the chromatic alpha complex and the six-pack.

\subsection{Persistent Homology} 
\label{sec:ph}

Persistent homology \cite{edelsbrunner2010} summarizes the shape of a point cloud $X$. 
Typically, the first step is to construct a nested family $K:=\{K_r\}_{r\in \R}$ of simplicial complexes on the vertex set $X$, called a \emph{simplicial filtration} or simply a \emph{filtration} on $X$. 
Fixing a coefficient field $\F$ and a homology degree $q\geq 0$, the evolution of the $q$-th homology group of $K$ over $\F$ is encoded by the \emph{$q$-th persistence diagram of $K$} \cite{edelsbrunner2002topological}, denoted by $\Dgm_q(K)$, which is a multiset of points $(b,d)\in\R\times (\R\cup \{\infty\})$ with $ b<d\leq\infty$.
For a point $(b, d)$ of $\Dgm_q(K)$, we call $b$ its \emph{birth}, $d$ its \emph{death}, and $d-b$ its \emph{persistence}. The point represents a homological feature of the filtration $K$ that appears at scale $b$ and disappears at scale $d$, with $d = \infty$ if it never disappears. 

\paragraph{Persistence images.}
Various vectorizations of persistence diagrams have been proposed for use in machine learning, including persistence landscapes~\cite{bubenik2015statistical} and persistence images~\cite{adams2017persistence}. Since we compare our experimental results with those in~\cite{bhaskar2023}, we use the persistence images employed in that work. In what follows, we briefly review the notion of the persistence image.

For each point $(b,d)$ in a persistence diagram $D$ with finite death, let $T(b,d):=(b,d-b)$, i.e., $T$ maps birth-death coordinates to birth-persistence coordinates. Let $T(D)$ be the multiset of points $T(b,d)\in \R^2$ obtained from all $(b,d)\in D$ with finite death.
The \emph{persistence surface} of $D$ is the function $\rho_D\colon\Rbb^2\to\Rbb$ given by
\(
\rho_D(z)
=
\sum_{u\in T(D)} f(u)\,\phi_u(z),
\)
where, for each $u\in\Rbb^2$, $\phi_u\colon\Rbb^2\to\Rbb$ is the normalized symmetric Gaussian with mean $u$ and variance $\sigma^2$, and $f\colon\Rbb^2\to\Rbb$ is a weight function that is nonnegative, continuous, piecewise differentiable, and zero along the horizontal line $y=0$.
Fixing a grid that divides a bounded rectangle in $\Rbb^2$ into $n$ rectangles $P_1,\ldots,P_n$, the \emph{persistence image} of $D$ is the vector
\[
\left(
\iint_{P_k}\rho_D(z)\,dz
\right)_{k=1}^{n}
\in\Rbb^n.
\]
When the weight function $f$ and its gradient are bounded, persistence images are known to be stable~\cite[Theorem~10]{adams2017persistence}.

In this work, following~\cite{bhaskar2023}, we use the persistence of each point in $D$ as its weight, i.e., $f(u):=f(T(b,d))=d-b$ for each
$(b,d)\in D$ of finite death. 

\subsection{Chromatic Alpha Complex and the Six-pack}
\label{sec:chromatic}

In this section, we review the notions of the chromatic alpha complex and the six-pack \cite{chromatic_alpha}.

A \emph{chromatic point cloud}, or a \emph{chromatic pattern} (in $\R^d$), refers to a point cloud $A \subset \Rbb^d$ together with a coloring map $\chi: A \to \Sigma$, where $\Sigma = \{0,1,\dots,s\}$ is a set of colors for some integer $s\geq0$. We denote the chromatic pattern simply by $\chi$. For each $j\in \Sigma$, we write $A_j = \chi^{-1}(j)$ and let $\chi|_j$ denote the restriction of $\chi$ to $A_j$.

\paragraph{The chromatic alpha filtration.}

Let $\chi:A\to \Sigma(=\{0,\ldots,s\})$ be a chromatic pattern in $\R^d$. For any $j\in \Sigma$ and any $a \in A_j$, the \emph{Voronoi domain of $a$ within its color} is defined as
\[
  \dom(a, A_j) := \{x\in \Rbb^d: \|x-a\| \leq \|x-a'\| \text{ for all } a'\in A_j\}.
\]
Then, the \emph{chromatic Delaunay complex} of $\chi$ is defined as
\[
  \Del(\chi) := \Bigl\{\emptyset \neq \nu \subseteq A : \bigcap_{a\in \nu} \dom(a, A_{\chi(a)}) \neq \emptyset \Bigr\}.
\]

A \emph{stack} in $\Rbb^d$ is a collection of $s+1$ concentric $(d-1)$-spheres $S_0,\ldots,S_s$, one for each color. The \emph{radius} of the stack is the maximum of the radii of $S_0,\ldots,S_s$.
The stack is said to be \emph{empty} if, for each $j \in \Sigma$, no point of $A_j$ lies in the open ball bounded by $S_j$. The stack is said to \emph{pass through} $\nu \subseteq A$ if, for each $j \in \Sigma$, $S_j$ passes through every point of $\nu \cap A_j$.

A nonempty subset $\nu \subseteq A$ belongs to $\Del(\chi)$ if and only if there exists an empty stack that passes through $\nu$ \cite[Lemma~3.1]{chromatic_alpha}. 
Hence, for every $\nu \in \Del(\chi)$, the set of empty stacks passing through $\nu$ is nonempty, and the \emph{radius function} $\Rad\colon \Del(\chi) \to \Rbb$, sending each $\nu \in \Del(\chi)$ to the radius of the smallest empty stack that passes through $\nu$, is well-defined.

The radius function is monotonic, that is, $\Rad(\mu)\leq\Rad(\nu)$ for $\mu,\nu\in \Del(\chi)$ with $\mu\subseteq \nu$. This is because every empty stack passing through $\nu$ also passes through $\mu$, so the smallest empty stack passing through $\mu$ has radius at most $\Rad(\nu)$.
Hence, for each $r\in \R$, the sublevel set $\Rad^{-1}(-\infty,r]\subseteq \Del(\chi)$ is a subcomplex of $\Del(\chi)$, leading to:

\begin{definition}[{\cite[Definition~3.2]{chromatic_alpha}}]
For a chromatic point cloud $\chi\colon A\to \Sigma$, the \emph{chromatic alpha complex} of $\chi$ with radius $r$ is $\Alf_r(\chi) := \Rad^{-1}(-\infty, r]$. We call $\Alf(\chi) := \{\Alf_r(\chi)\}_{r\in \Rbb}$ the \emph{chromatic alpha filtration} of $\chi$.
\end{definition}

We remark that, since all points of $A_j$ have the same color, $\Alf_r(\chi|_j)$ is the ordinary alpha complex of $A_j$ with radius $r$~\cite{edelsbrunner2010}. For each color $j \in \Sigma$, we have: 
\begin{equation}
\Alf_r(\chi|_j)\subseteq\Alf_r(\chi)
\qquad\text{for every }r\in \Rbb
\label{eq:chromatic-inclusion}
\end{equation}
\cite[Lemma~3.3(ii)]{chromatic_alpha}. Hence, we obtain an inclusion of filtrations $\Alf(\chi|_j)\hookrightarrow\Alf(\chi)$. This allows us to define the six-pack of this inclusion, as described below.

\paragraph{The six-pack of persistence diagrams.}

Let $L=\{L_r\}_{r\in\R}$ and $K=\{K_r\}_{r\in\R}$ be any two simplicial filtrations such that $L_r\subseteq K_r$ for every $r\in \R$, i.e., we have an inclusion $L\hookrightarrow K$.
Applying degree-$q$ homology over $\mathbb F$ gives a morphism of persistence modules
\(
i_q:H_q(L)\to H_q(K)
\)
whose component at each $r$ is the linear map induced by the inclusion $L_r\subseteq K_r$.
The kernel $\ker i_q$, image $\im i_q$, and cokernel $\coker i_q$ taken at each $r$, with the induced structure maps, are themselves persistence modules. In addition, the inclusion $L \hookrightarrow K$ induces the relative persistence module $H_q(K,L)$ with the induced structure maps~\cite{chromatic_alpha}.

From now on, we refer to persistence diagrams simply as \emph{diagrams}.

\begin{definition}[\cite{chromatic_alpha}]
Let $L\hookrightarrow K$ be an inclusion of simplicial filtrations. The \emph{six-pack of the inclusion $L\hookrightarrow K$ in degree $q$} is the following six-tuple of diagrams:
\[
\bigl(\Dgm(H_q(L)),\, \Dgm(H_q(K)),\, \Dgm(\ker i_q),\, \Dgm(\im i_q),\, \Dgm(\coker i_q),\, \Dgm(H_q(K,L))\bigr).
\]
We call the six entries of the six-pack in degree $q$ the domain, codomain, kernel, image, cokernel, and relative entries, respectively.
\end{definition}

\section{Experimental Results}
\label{sec:results}

As mentioned in the introduction, we compare the performance of various data-analysis tasks when using two different summaries of chromatic patterns $\chi$: the six-pack $SP_\chi$ and its ordinary persistent homology subcollection $B_\chi$, formed by retaining only the domain and codomain diagrams of $SP_\chi$.
Each of $B_\chi$ and $SP_\chi$ will be formalized as a map from a finite index set  to the space $\mathcal{D}$ of persistence diagrams, described as follows.

For a chromatic pattern $\chi\colon A\to\Sigma$ in $\Rbb^d$, we consider the six-packs of the inclusions $\Alf(\chi|_j)\hookrightarrow\Alf(\chi)$  for all colors $j\in\Sigma$ (cf. \Cref{eq:chromatic-inclusion}). Each diagram of these six-packs is thus specified by its \texttt{color} $j$, \texttt{homology degree} $q$, and \texttt{entry} $i$ (i.e., $i$ is either domain, codomain, kernel, image, cokernel, or relative). 
Hence, the collection of these six-packs over all colors and all homology degrees can naturally be regarded as a map from the set of indices $(j,q,i)$ to $\mathcal{D}$ that assigns to each index the diagram it specifies.
Note however that, since the codomain diagrams do not depend on color $j$, we will index them without a color to avoid redundancy. Note also that, in homology degree greater than $d$, all diagrams in the six-packs are empty (a proof is provided in \Cref{app:vanishing}), so we use only degrees $0, \ldots, d$ in what follows.

Taking these into account, we define $SP_\chi$ as the map
\[
\begin{aligned}
SP_\chi\colon\ \mathcal{A}_{SP_\chi}&\longrightarrow\mathcal{D}\\
(j,q,i)&\longmapsto\text{the $i$ entry of the six-pack of $\Alf(\chi|_j)\hookrightarrow\Alf(\chi)$ in degree $q$},\\
(q,\text{codomain})&\longmapsto\Dgm_q(\Alf(\chi)),
\end{aligned}
\]
where
\begin{equation}\label{eq:ASP}
\begin{aligned}
\mathcal{A}_{SP_\chi}:={}&\bigl\{(j,q,i) : j\in\Sigma,\ q\in \{0, \ldots, d\},\ i\in\{\text{domain},\text{kernel},\text{image},\text{cokernel},\text{relative}\}\bigr\}\\
&\cup\bigl\{(q,\text{codomain}) : q\in \{0, \ldots, d\}\bigr\}.
\end{aligned}
\end{equation}

Then, we define $B_\chi$ as the restriction of the map $SP_\chi$ to 
\begin{equation}\label{eq:AB0}
\mathcal{A}_{B_\chi} := \{(j, q, \text{domain}): j\in \Sigma, \ q\in \{0, \ldots, d\}\} \cup \{(q, \text{codomain}): q\in \{0, \ldots, d\}\}.
\end{equation}

As outlined in \hyperref[sec:contributions]{\textbf{Our contributions}}, the remainder of this section compares the performance of $B_\chi$ and $SP_\chi$ on Bi-512 and six real-world benchmarks.
We remark that, for each experiment in this section, all factors other than the choice between $B_\chi$ and $SP_\chi$ are held fixed, e.g., the data splits, the vectorization method, and the classification method. Thus, the difference in performance reflects the effects of the inter-color mingling information that $SP_\chi$ additionally captures beyond $B_\chi$.
We test the statistical significance of the difference in performances between using $B_\chi$ and $SP_\chi$ in all experiments of this section.

All code for our experiments is available at \href{https://github.com/hjxarchive/On-the-Value-of-Chromatic-Information-in-Persistent-Homology}{\textcolor{blue}{this GitHub repository}}.
We also report the running time and memory usage for computing the six-pack on all benchmarks in \Cref{tab:cost}.

\subsection{Classification on Bi-512}
\label{sec:results-synthetic}

As explained in the introduction, varying each of the three adhesion parameters in the agent-based model of~\cite{bhaskar2023} over eight values yields $512=8\times8\times8$ parameter settings. For each setting, we run three simulations (as in \cite{bhaskar2023}), producing $1,536=3\times 8\times8\times 8$ chromatic patterns, twelve of which are  illustrated in \Cref{fig:bi512-all-classes}.
By manual inspection, we assign each of these chromatic patterns to one of the twelve morphological classes I--XII specified in~\cite{bhaskar2023}. However, the authors of~\cite{bhaskar2023} do not specify how patterns that clearly match none of these classes should be assigned. Since arbitrarily assigning such patterns to classes could distort the measured performance, we exclude them from the analysis; this excludes 88 chromatic patterns, and we carry out classification experiments on the remaining 1,448 patterns $\chi$ using both $B_{\chi}$ and $SP_{\chi}$ (see \Cref{tab:app:rubric} in the Appendix for details).
Since the patterns are planar and bi-chromatic, with red ($R$) and green ($G$) colors, the index sets of $SP_\chi$ and $B_\chi$ for Bi-512 are given by \Cref{eq:ASP,eq:AB0}, respectively, with $d=2$ and $\Sigma=\{R,G\}$.

As mentioned in the introduction, we adopt the experimental setting of~\cite{bhaskar2023} as closely as possible. First of all, as in~\cite{bhaskar2023}, we vectorize the diagrams in $SP_\chi$ and $B_\chi$ as persistence images with the same hyperparameters.
We however note that, because the publicly released code of~\cite{bhaskar2023} does not include an implementation of its classification experiments, it is difficult to exactly reproduce these experiments, including their dimension-reduction and classification methods. We hence choose our dimension-reduction and classification methods as follows.
\begin{itemize}
    \item Among the four dimension-reduction methods used in~\cite{bhaskar2023}, three methods (PHATE~\cite{moon2019phate}, UMAP~\cite{mcinnes2018umap}, and an autoencoder~\cite{hinton2006reducing}) require certain choices of hyperparameters and random seeds that are not specified therein. We therefore use the only method free of these issues, namely Principal Component Analysis (PCA)~\cite{pearson1901lines}; See \Cref{app:bi512} for more details on our implementation of PCA and on the Bi-512 dataset.
    \item Owing to the difficulty in reproducing their classification method, we use Random Forest (RF)~\cite{breiman2001random} as one of our two classification methods, as it is known to achieve high performance across a wide variety of classification tasks~\cite{fernandez2014we}. We refer to this classification method as the \emph{RF method}. The other classification method, called the \emph{hierarchical clustering-based method} or simply the \emph{HC-based method}, is our own implementation of the approach used in~\cite{bhaskar2023}, which employs hierarchical clustering with Ward linkage~\cite{ward1963hierarchical} in a specific manner. 
\end{itemize}
The HC-based method is described more specifically as follows. 
From the dendrogram obtained by applying Ward-linkage hierarchical clustering to the 1,448 chromatic patterns, we choose the resolution level that
yields twelve clusters, equal to the number of morphological classes. We then choose a one-to-one matching between the clusters and the morphological classes that maximizes the number of correctly classified patterns. Each chromatic pattern is then assigned to the class matched to its cluster. 

For both RF and HC-based methods, performance is measured by macro F1 score, a widely used evaluation metric for multi-class classification~\cite{opitz2024closer}.
For the RF method, performance is evaluated by five-fold cross-validation, grouped by adhesion parameter settings.
In contrast, the HC-based method does not require any data split.
As mentioned in \Cref{sec:results}, for both methods, we test the statistical significance of the difference in macro F1 score between using $B_\chi$ and using $SP_\chi$, with the two-sided \emph{paired bootstrap}. This test is widely used to compare the performance of machine learning methods on the same benchmark~\cite{dror2018hitchhiker, koehn2004statistical}.

The results are summarized in \Cref{tab:levels}: Using $SP_\chi$ instead of $B_\chi$ increases the macro F1 score of RF from $0.8307$ to $0.8766$, an improvement of $\Delta=0.0460$. 
 For this improvement under the RF method, two-sided $p$-value is $2.0\times10^{-4}$, the smallest attainable value with 10,000 resamples, which is notably smaller than the conventional significance levels $0.05$ and $0.01$.
This means that, if there were no difference between $SP_\chi$ and $B_\chi$, observing a difference at least as large in magnitude as the observed one would be very unlikely, providing strong evidence against the null hypothesis.
Moreover, the 95\% confidence interval (CI) for the improvement from using $SP_\chi$ instead of $B_\chi$ is $[0.0274,0.0609]$, which lies entirely above zero. Together with the low $p$-value, this indicates that using $SP_\chi$ instead of $B_\chi$ yields a statistically significant improvement in classification performance on Bi-512. The results from the HC-based method show a similar trend.

\begin{table}[tbp]
\centering
\caption{Classification performance on Bi-512 under the RF and HC-based methods.
For RF, macro F1 score is reported as mean $\pm$ sample standard deviation over ten RF seeds. For the HC-based method, macro F1 score is computed only once from all 1,448 chromatic patterns.
The 95\% confidence intervals and two-sided $p$-values are from 10,000 resamples of the paired bootstrap.
Both $p$-values coincide with the smallest attainable value when using 10,000 resamples, providing strong evidence for the statistical significance of the difference $\Delta$.}

\label{tab:levels}
\small
\setlength{\tabcolsep}{5pt}
\renewcommand{\arraystretch}{1.15}
\begin{tabular}{lccccc}
\toprule
Method & $B_\chi$ & $SP_\chi$ & $\Delta=SP_\chi - B_\chi$& 95\% CI & $p$ \\
\midrule
RF & $0.8307 \pm 0.0032$ & $0.8766 \pm 0.0021$ & $+0.0460$ & $[0.0274,\ 0.0609]$ & $2.0\times10^{-4}$ \\
HC-based& $0.6543$ & $0.7804$ & $+0.1262$ & $[0.0782,\ 0.1529]$ & $2.0\times10^{-4}$ \\
\bottomrule
\end{tabular}
\end{table}

\subsection{Per-class error analysis}
\label{sec:results-classwise}

To investigate in depth the source of the improvement obtained by using $SP_\chi$ instead of $B_\chi$ on Bi-512, we perform a per-class error analysis of the classification results. As noted in \Cref{sec:results-synthetic}, the experiment of~\cite{bhaskar2023} is difficult to reproduce exactly, so we adopted RF as our classification method. Accordingly, we perform a per-class error analysis on the results of RF.
We examine the F1 score of each class, together with its \emph{precision} and \emph{recall}, which reflect two different types of misclassification~\cite{christen2023review}, as explained below.

\begin{figure}[p]
\centering
\includegraphics[
  width=\linewidth,
  height=0.90\textheight,
  keepaspectratio
]{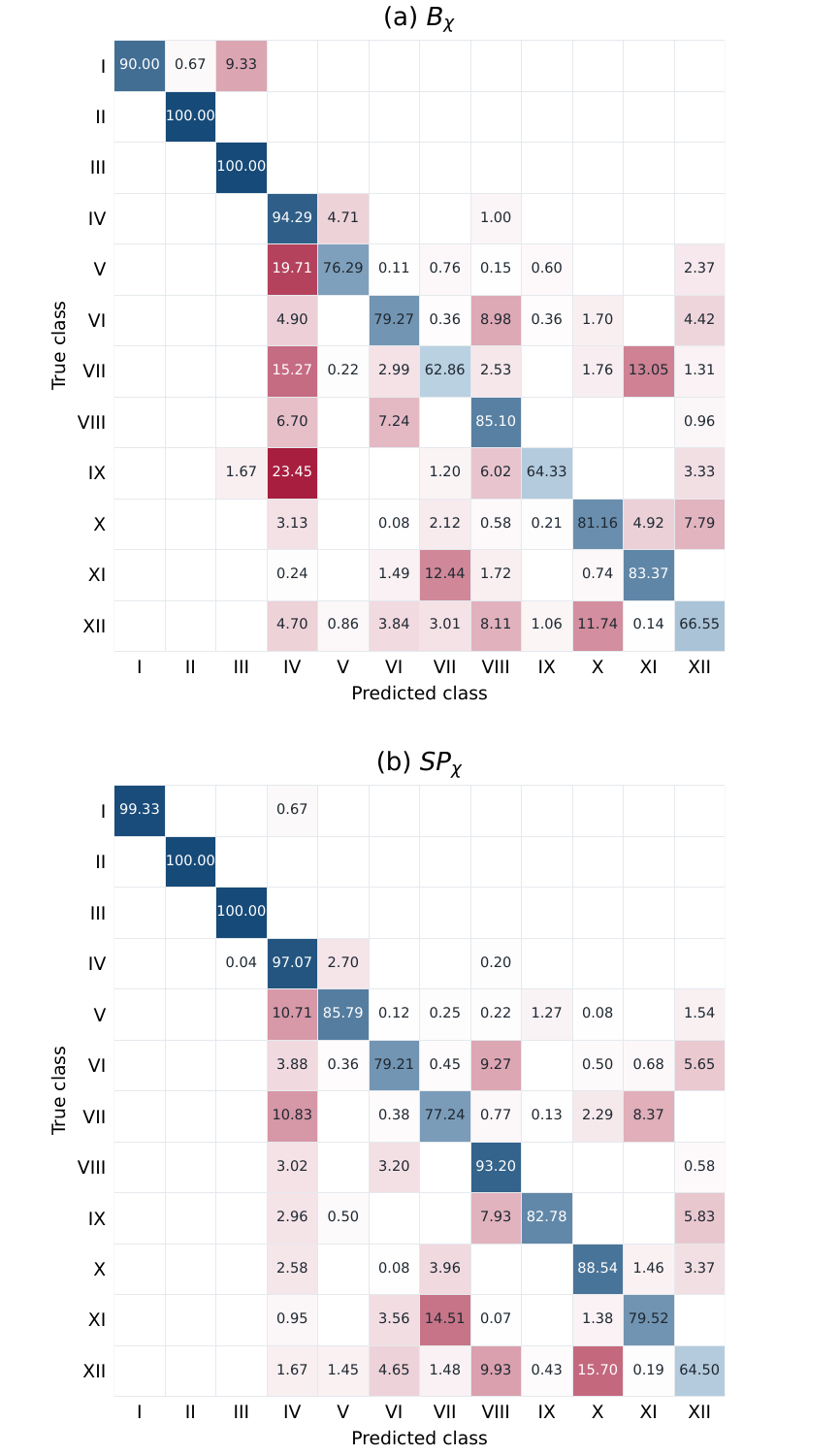}
\caption{
Confusion matrices of RF on Bi-512 for (a) $B_\chi$ and (b) $SP_\chi$, averaged over ten RF seeds.
The entry in row $i$ and column $j$ is the percentage of chromatic patterns of class $i$ that are predicted as class $j$. Each row therefore sums to 100\%, and the diagonal entries are the recalls of the classes. 
The decreases in the off-diagonal entries from (a) to (b) are notable, indicating the greater discriminating power of $SP_\chi$ over $B_\chi$.
Blank entries are zero.
}
\label{fig:bi512-revised-confusion}
\end{figure}

For each class, precision is the ratio
\[
\frac{\text{(number of patterns correctly predicted to belong to the class)}}
{\text{(number of patterns predicted to belong to the class)}},
\]
whereas recall is the ratio
\[
\frac{\text{(number of patterns correctly predicted to belong to the class)}}
{\text{(number of patterns that actually belong to the class)}}.
\]
Thus, precision measures how reliable the predictions of the class are, while recall measures how successfully the patterns actually belonging to the class are identified. The F1 score is the harmonic mean of precision and recall. 
\Cref{tab:perclass} reports these three scores for each class. We also report the confusion matrices in \Cref{fig:bi512-revised-confusion}, which show how patterns from each class are misclassified as other classes, information that is not captured in \Cref{tab:perclass}.

\begin{table}[tbp]
\centering
\caption{
Precision, recall, and F1 scores of each class in the RF classification results on Bi-512. 
For each of Classes I--XII, $n$ denotes the number of patterns assigned to that class by manual inspection.
All scores are averaged over ten RF seeds.
$\Delta F_1$ denotes $SP_\chi-B_\chi$.
Bold values are statistically significant at the $0.05$ level after Holm adjustment; the 95\% CIs and $p$-values for all classes are given in \Cref{tab:app:perclass}.
}
\label{tab:perclass}
\small
\setlength{\tabcolsep}{4pt}
\renewcommand{\arraystretch}{1.12}
\begin{tabular}{lrrrrrrrr}
\toprule
& & \multicolumn{2}{c}{Precision (\%)}
  & \multicolumn{2}{c}{Recall (\%)}
  & \multicolumn{3}{c}{F1 score} \\
\cmidrule(lr){3-4}
\cmidrule(lr){5-6}
\cmidrule(lr){7-9}
Class & $n$
& $B_\chi$ & $SP_\chi$
& $B_\chi$ & $SP_\chi$
& $B_\chi$ & $SP_\chi$ & $\Delta F_1$ \\
\midrule
I    &  24 & 100.00 & 100.00 & 90.00 & 99.33 & 0.9418 & 0.9964 & $+0.0545$ \\
II   &  72 &  99.88 & 100.00 & 100.00 & 100.00 & 0.9994 & 1.0000 & $+0.0006$ \\
III  &  72 &  97.06 &  99.85 & 100.00 & 100.00 & 0.9847 & 0.9992 & $+0.0145$ \\
IV   & 261 &  72.27 &  82.89 & 94.29 & 97.07 & 0.8156 & 0.8932 & $\textbf{+0.0776}$\\
V    & 260 &  93.63 &  95.93 & 76.29 & 85.79 & 0.8375 & 0.9053 & $\textbf{+0.0678}$\\
VI   & 115 &  81.48 &  85.51 & 79.27 & 79.21 & 0.7988 & 0.8209 & $+0.0221$ \\
VII  &  82 &  68.22 &  71.45 & 62.86 & 77.24 & 0.6468 & 0.7375 & $+0.0907$\\
VIII & 184 &  86.33 &  88.27 & 85.10 & 93.20 & 0.8525 & 0.9058 & $\textbf{+0.0533}$\\
IX   &  32 &  86.52 &  88.93 & 64.33 & 82.78 & 0.7231 & 0.8485 & $+0.1255$\\
X    & 124 &  87.66 &  85.89 & 81.16 & 88.54 & 0.8384 & 0.8709 & $+0.0326$ \\
XI   & 135 &  86.89 &  91.14 & 83.37 & 79.52 & 0.8472 & 0.8460 & $-0.0012$ \\
XII  &  87 &  70.82 &  77.60 & 66.55 & 64.50 & 0.6824 & 0.6959 & $+0.0135$ \\
\midrule
Total & 1,448 & & & & & & & \\
Average &  & 85.90 & 88.96 & 81.94 & 87.27 & 0.8307 & 0.8766 & $+0.0460$ \\
\bottomrule
\end{tabular}
\end{table}

As shown in \Cref{tab:perclass}, using $SP_\chi$ instead of $B_\chi$ increases the F1 score of eleven of the twelve classes. We test the statistical significance of these $\Delta F_1$ values with the paired bootstrap, as in \Cref{sec:results-synthetic}. 
In addition, we apply the \emph{Holm adjustment}~\cite{holm1979simple}, which corrects for the increased risk of false rejections that arises when multiple hypotheses are tested simultaneously. In such multiple testing, the probability of making at least one false rejection, called the \emph{family-wise error rate} (FWER), can increase as the number of hypotheses grows, so significance judged from unadjusted $p$-values can be overstated. The Holm adjustment, a widely used multiple-testing correction, adjusts the $p$-values so that the FWER is controlled at the chosen significance level. After this adjustment, three of the increases remain statistically significant.

To identify the source of these increases, we next analyze the misclassifications in detail.
Under $B_\chi$, the most frequent misclassifications are those of classes V, VII, and IX as class IV. These misclassifications correspond to the three largest off-diagonal entries in the fourth column of the matrix in \Cref{fig:bi512-revised-confusion}(a), namely $19.71\%$, $15.27\%$, and $23.45\%$, respectively. Under $SP_\chi$, they decrease to $10.71\%$, $10.83\%$, and $2.96\%$, that is, by $9.00$, $4.44$, and $20.49$ percentage points, respectively, as shown in the fourth column of the matrix in \Cref{fig:bi512-revised-confusion}(b). Since $SP_\chi$ correctly classifies many of the patterns of classes V, VII, and IX that $B_\chi$ assigns to class IV, fewer patterns of other classes are predicted as class IV, and the precision of class IV increases by $10.62$ percentage points, from $72.27\%$ to $82.89\%$. Correspondingly, the recalls of classes V, VII, and IX increase from $76.29\%$, $62.86\%$, and $64.33\%$ to $85.79\%$, $77.24\%$, and $82.78\%$, that is, by $9.50$, $14.38$, and $18.45$ percentage points, respectively. Consequently, the reduction of these misclassifications contributes to the F1 score gains of these four classes, which are the four largest among the twelve classes (\Cref{tab:perclass}).

\begin{figure}[tbp]
\centering
\includegraphics[
  width=\linewidth,
  height=0.86\textheight,
  keepaspectratio
]{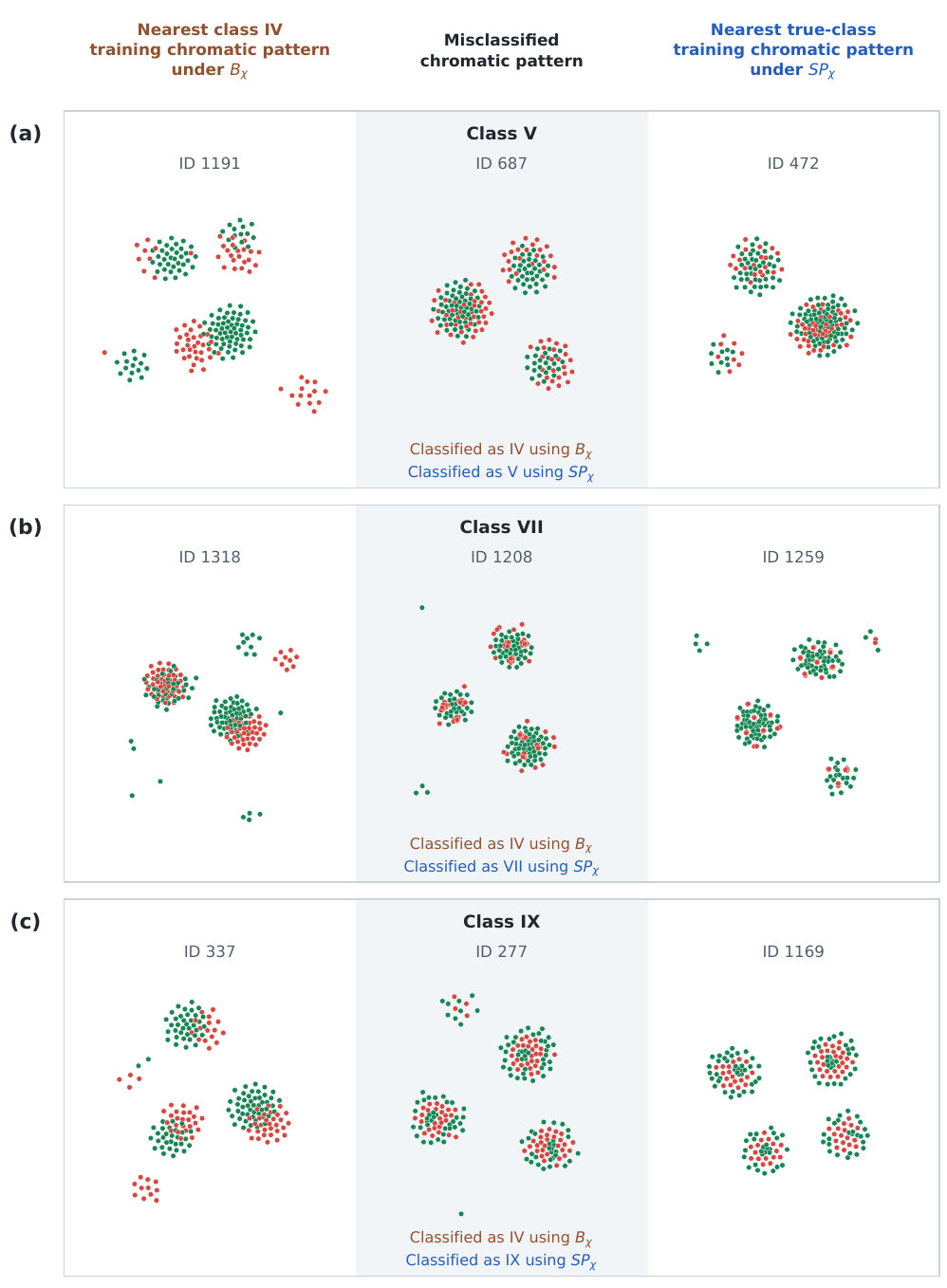}
\caption{
Examples of chromatic patterns from classes V, VII, and IX that RF misclassifies as class IV when using $B_\chi$ but classifies correctly when using $SP_\chi$ are shown in the middle column of rows (a)--(c).
In each row, the left column shows, among the patterns of class IV, the one closest to the pattern in the middle column. The right column shows the same for the true class of that pattern.
Closeness is measured by RF proximity~\cite{breiman2001random} under the RFs using $B_\chi$ and $SP_\chi$ for the left and right columns, respectively.
The number above each pattern is its ID in Bi-512.
See \Cref{app:bi512} for the definition of RF proximity and details on the selection of these patterns.
}
\label{fig:bi512-corrected-examples}
\end{figure}

To illustrate why $B_\chi$ makes these misclassifications, \Cref{fig:bi512-corrected-examples} shows examples of chromatic patterns from classes V, VII, and IX that $B_\chi$ misclassifies as class IV and $SP_\chi$ classifies correctly. Visually, these patterns are clear instances of their true classes: each resembles the pattern of its true class in the right column more than that of class IV in the left column. However, these patterns are similar to the patterns of class IV in all-color and per-color structures. Thus, $B_\chi$, which captures only these structures, fails to distinguish them from the patterns of class IV and misclassifies them as class IV. In contrast, $SP_\chi$ additionally captures inter-color mingling structure, which differs between class IV and classes V, VII, and IX, and thus classifies them correctly.

Chromatic patterns of other classes, such as VI, VIII, and XII, are also misclassified as class IV under $B_\chi$. $SP_\chi$ reduces these misclassifications, which also contributes to the increase in the precision of class IV. 
Beyond those as class IV, similar misclassifications occur between other classes, such as those of class I as class III, of class VII as class XI, of class VIII as class VI, and of class X as classes XI and XII (compare rows I, VII, VIII, and X in the two matrices in \Cref{fig:bi512-revised-confusion}). $SP_\chi$ reduces these misclassifications in the same way, and these reductions likewise contribute to the improvement in classification performance shown in \Cref{tab:perclass}.

The per-class error analysis thus reveals how the improvement from using $SP_\chi$ instead of $B_\chi$ in \Cref{sec:results-synthetic} arises. Specifically, $B_\chi$ misclassifies chromatic patterns between classes that are similar in all-color and per-color structures, and the improvement comes mainly from $SP_\chi$ reducing these misclassifications by capturing the differences in their inter-color mingling structures.

\subsection{Class separation under the RMS bottleneck distance}
\label{sec:results-geometry}
The preceding classification experiments involve several nontrivial choices, such as the vectorization, classification, and dimension-reduction methods. To eliminate the effects of such choices, we directly compare how well the twelve morphological classes are separated using distances between $SP_\chi$ and between $B_\chi$. One of the most widely used metrics on persistence diagrams is the \emph{bottleneck distance} $d_B$ ~\cite{edelsbrunner2010}. Using this metric, we define the corresponding \emph{root-mean-square (RMS) bottleneck distance} on $\{SP_\chi\}_{\chi\in\text{Bi-512}}$ and $\{B_\chi\}_{\chi\in\text{Bi-512}}$:

\begin{definition}
Let $\mathcal{A}$ be a finite set. For any two maps $F,F'\colon\mathcal{A}\to\mathcal{D}$, the \emph{root-mean-square (RMS) bottleneck distance} between them is
\begin{equation}
  d_{\mathrm{RMS\text{-}B}}(F,F') := \left( \frac{1}{|\mathcal{A}|}\sum_{a \in \mathcal{A}} d_{\mathrm B}\bigl(F(a),F'(a)\bigr)^2 \right)^{1/2}.
  \label{eq:diagram-rms}
\end{equation}
\end{definition}
Recall that, for each pattern $\chi$, $SP_\chi$ and $B_\chi$ are maps from finite index sets to the set $\mathcal{D}$ of persistence diagrams (cf. \Cref{eq:ASP,eq:AB0}). This allows us to define, for any patterns $\chi,\chi'$, the RMS bottleneck distances between $SP_\chi$ and $SP_{\chi'}$ and between $B_\chi$ and $B_{\chi'}$.

We consider three widely used class separability measures: (1) \emph{PERMANOVA} (permutational multivariate analysis of variance) $R^2$~\cite{anderson2001new} measures how tightly chromatic patterns are grouped by class relative to their overall spread: It is defined as $1-\mathrm{SS}_W/\mathrm{SS}_T$, where $\mathrm{SS}_T$ is the sum of squared distances over all pairs of chromatic patterns in Bi-512, divided by the total number of patterns, and $\mathrm{SS}_W$ is obtained by computing the analogous quantity separately within each class and then summing over all classes.
(2) \emph{Silhouette}~\cite{rousseeuw1987silhouettes} measures how much closer each chromatic pattern is to its own class than to the nearest other class. For each chromatic pattern, its silhouette value is defined as $(b-a)/\max\{a,b\}$, where $a$ and $b$ are the mean distances from that pattern to its own class and to the nearest other class, respectively.
(3) \emph{10-nearest-neighbor (10-NN) purity} (also known as \emph{neighborhood hit}~\cite{paulovich2008least}) measures how strongly each chromatic pattern is surrounded by patterns from its own class: For each chromatic pattern, we first exclude all patterns from the same adhesion-parameter setting and then identify its ten nearest neighbors among the remaining patterns. Then, its 10-NN purity is defined as the fraction of these ten neighbors that belong to its own class.
For each of the last two measures, the per-class value is obtained by averaging the measure over all chromatic patterns in that class, and their macro versions are the means of their per-class values over the twelve classes.

We test the statistical significance of the differences in these measures between $B_\chi$ and $SP_\chi$ using the \emph{delete-one jackknife}~\cite{quenouille1956notes,tukey1958bias}, rather than the paired bootstrap used in the preceding sections. The reason is that bootstrap-based significance testing can be unreliable for quantities computed from pairwise distances between data points, such as the three measures above~\cite{dangella2026species}, whereas the jackknife is recommended in this setting~\cite{clarke2002confidence,dangella2026species}.
We also apply the Holm adjustment as in \Cref{sec:results-classwise}, since the three measures are tested together.

\Cref{tab:latent} reports these three measures for $B_\chi$ and $SP_\chi$. Using $SP_\chi$ instead of $B_\chi$ raises the PERMANOVA $R^2$ from $0.2206$ to $0.2356$, the macro silhouette from $-0.0046$ to $0.0159$, and the macro 10-NN purity from $0.5222$ to $0.5668$. The 95\% confidence intervals of all three increases lie entirely above zero, and the corresponding Holm-adjusted $p$-values are at most $2.89\times 10^{-4}$. Thus, using $SP_\chi$ yields significantly better class separation than using $B_\chi$.

\begin{table}[h]
\centering
\caption{Class separability measures on Bi-512 under the RMS bottleneck distance.
Both unadjusted and Holm-adjusted $p$-values are reported for two-sided delete-one jackknife tests over adhesion parameter settings, with Holm adjustment across the three measures.
The 95\% CIs are pointwise and are from the same jackknife.
We note that Holm-adjusted $p$-values can coincide even when their corresponding unadjusted values are distinct, as in the case of macro silhouette and macro 10-NN purity.
}
\label{tab:latent}
\small
\setlength{\tabcolsep}{3pt}
\renewcommand{\arraystretch}{1.15}
\begin{tabular}{@{}lrrrrr@{}}
\toprule
Measure
& $B_\chi$
& $SP_\chi$
& \shortstack{$\Delta=SP_\chi-B_\chi$\\{[}95\% CI{]}}
& \shortstack{Unadjusted\\$p$}
& \shortstack{Holm-adjusted\\$p$} \\
\midrule
PERMANOVA $R^2$ ($\uparrow$)
& 0.2206 & 0.2356
& $+0.0150$ [0.0069, 0.0231]
& $2.89\times10^{-4}$
& $2.89\times10^{-4}$ \\
Macro silhouette ($\uparrow$)
& $-0.0046$ & 0.0159
& $+0.0205$ [0.0118, 0.0292]
& $4.55\times10^{-6}$
& $1.27\times10^{-5}$ \\
Macro 10-NN purity ($\uparrow$)
& 0.5222 & 0.5668
& $+0.0445$ [0.0257, 0.0634]
& $4.24\times10^{-6}$
& $1.27\times10^{-5}$ \\
\bottomrule
\end{tabular}
\end{table}

\begin{table}[h]
\centering
\caption{Class separability measures for $B_\chi$ and $SP_\chi$ under random assignment of the morphological classes. Entries give the mean and central 95\% range over 9,999 permutations of the class assignments between adhesion parameter settings, with distances held fixed. For each measure and each of $B_\chi$ and $SP_\chi$, no permutation reached the observed value in \Cref{tab:latent} (one-sided $p=10^{-4}$, the smallest attainable value; $6\times10^{-4}$ after Holm adjustment across the six tests).}
\label{tab:latent-null}
\small
\setlength{\tabcolsep}{5pt}
\renewcommand{\arraystretch}{1.15}
\begin{tabular}{lrrrr}
\toprule
Measure& $B_\chi$ mean & $B_\chi$ 95\% range & $SP_\chi$ mean & $SP_\chi$ 95\% range \\
\midrule
PERMANOVA $R^2$ & 0.0119 & $[0.0077,\ 0.0177]$ & 0.0119 & $[0.0085,\ 0.0165]$ \\
Macro silhouette & $-0.0679$ & $[-0.1053,\ -0.0452]$ & $-0.0661$ & $[-0.1083,\ -0.0422]$ \\
Macro 10-NN purity & 0.0817 & $[0.0755,\ 0.0888]$ & 0.0820 & $[0.0755,\ 0.0891]$ \\
\bottomrule
\end{tabular}
\end{table}

These improvements are not small changes between near-random values: for both $B_\chi$ and $SP_\chi$, all three measures significantly exceed their values under random assignment of the morphological classes, rejecting the null hypothesis that the classes have no relation to the geometry of the metric space (\Cref{tab:latent-null}). Under random assignment, the three measures average about $0.01$, $-0.07$, and $0.08$, respectively, for both $B_\chi$ and $SP_\chi$. Using $SP_\chi$ thus further improves a class separation that is already substantial when using $B_\chi$.

This analysis uses only the RMS bottleneck distance and is therefore free of the choices made in the earlier classification experiments. These results corroborate the conclusion that the significant performance improvement of $SP_\chi$ in \Cref{sec:results-synthetic} stems from its greater discriminative power rather than from those choices.

\subsection{Experimental results on real-world benchmarks}
\label{sec:results-realworld}

We next examine whether the performance advantage of using $SP_\chi$ over $B_\chi$ persists across real-world benchmarks.
As noted in the introduction, chromatic data arise naturally in molecular systems, human interactions, and cardiac anatomy. We therefore evaluate $SP_\chi$ and $B_\chi$ on six real-world benchmarks drawn from these three application domains.

The color labels of the benchmarks are as follows: atomic elements in SMP/QM9~\cite{ramakrishnan2014qm9, townshend2021atom3d}, ligand and protein in PDBbind v2020~\cite{moon2024pignet2,wang2004pdbbind}, the two protein partners in DOCKGROUND~\cite{pointde2023, dockgroundset1}, the two actors in SBU and NTU60-Mutual~\cite{ntu,sbu}, and the anatomical compartments of the heart in ACDC~\cite{bernard2018acdc}.
The corresponding tasks are molecular-property prediction, protein-ligand binding-affinity prediction, near-native docking-pose ranking, mutual-action recognition, and cardiac disease classification, respectively. 

For consistency with \Cref{sec:results-synthetic}, we use RF with the same hyperparameters as in that section for the real-world benchmarks as well, except for SMP/QM9, whose large size makes RF training computationally too costly. For SMP/QM9, we instead use \emph{ridge regression}, which has a low computational cost and has been applied to molecular-property prediction on QM9~\cite{tynes2024linear}.
The hyperparameters of both RF and ridge regression are specified in our repository.
As in \Cref{sec:results-synthetic,sec:results-classwise}, we test the statistical significance of each improvement with the paired bootstrap and apply the Holm adjustment across the six benchmarks.

\begin{table}[tbp]
\centering
\small
\caption{Results on the six real-world benchmarks (see \Cref{tab:app:benchmarks} in the Appendix for details of the benchmarks, including their evaluation metrics).
Arrows in the Metric column indicate the direction of better performance, and a positive improvement indicates that $SP_\chi$ outperforms $B_\chi$; improvements in accuracy are reported in percentage points.
The pointwise 95\% CIs and two-sided $p$-values are from 10,000 resamples of the paired bootstrap,
and the $p$-values are Holm-adjusted across the six benchmarks;
bold values are below $0.05$, meaning that the corresponding improvements are statistically significant at the $0.05$ level. Among them, the values for SMP/QM9 and SBU coincide with the smallest Holm-adjusted $p$-value attainable with 10,000 resamples, which is 0.0012.
RF scores are averaged over ten seeds.
}
\label{tab:rw-overview}
\setlength{\tabcolsep}{3pt}
\renewcommand{\arraystretch}{1.15}
\begin{tabular}{@{}llrrrr@{}}
\toprule
Benchmark & Metric & $B_\chi$ & $SP_\chi$ & Improvement [95\% CI] & Holm $p$ \\
\midrule
SMP/QM9 & Mean MAD-norm.\ MAE $\downarrow$ & 0.2544 & 0.2413 & $+0.0131$ [0.0125, 0.0138] & \textbf{0.0012} \\
PDBbind v2020 & Affinity Pearson $r$ $\uparrow$ & 0.7667 & 0.7743 & $+0.0076$ [$-0.0032$, 0.0194]& 0.3364 \\
DOCKGROUND & MRR $\uparrow$ & 0.4706 & 0.5415 & $+0.0709$ [0.0196, 0.1389] & \textbf{0.0104} \\
SBU & Mean fold accuracy $\uparrow$ & 50.76 & 53.54 & $+2.78$ [1.59, 3.95] & \textbf{0.0012} \\
NTU60-Mutual & Clip accuracy $\uparrow$ & 63.52 & 65.80 & $+2.28$ [0.67, 3.24] & \textbf{0.0114} \\
ACDC & Patient accuracy $\uparrow$ & 87.40 & 87.50 & $+0.10$ [$-1.00$, 1.30]& 0.9703 \\
\bottomrule
\end{tabular}
\end{table}

The results are shown in \Cref{tab:rw-overview}. 
Using $SP_\chi$ yields better performance than using $B_\chi$ on all six benchmarks. In addition, after Holm adjustment, the improvements on four of them (SMP/QM9, DOCKGROUND, SBU, and NTU60-Mutual) are statistically significant.

\section{Conclusion}
\label{sec:conclusion}

In this work, we addressed \textbf{Question} on both synthetic and real-world benchmarks. We compared $B_\chi$ and $SP_\chi$ with all other factors held fixed and tested the statistical significance of every difference. On Bi-512, using $SP_\chi$ significantly improves classification performance and also separates the morphological classes significantly better under the RMS bottleneck distance. Even on the real-world benchmarks, the advantage of $SP_\chi$ over $B_{\chi}$ observed on Bi-512 persists across all six benchmarks and is statistically significant on four of them.

Overall, our results provide strong empirical evidence that the six-pack is an effective invariant for chromatic data analysis and that incorporating chromatic information adds practical value to persistent homology.

\bibliography{bib}

\clearpage
\appendix

\section{Further details for Section 2
}
\label{app:vanishing}

The following lemma justifies the restriction to homology degrees $0, \ldots, d$ in \Cref{eq:ASP,eq:AB0}.

\begin{lemma}\label{lem:vanishing}
Let $\chi\colon A\to\Sigma$ be a chromatic pattern in $\R^d$ with $d\geq1$, and let $j\in\Sigma$. In the six-pack of $\Alf(\chi|_j)\hookrightarrow\Alf(\chi)$ in degree $q$, the domain, codomain, kernel, image, and cokernel diagrams are empty for $q\geq d$, and the relative diagram is empty for $q\geq d+1$.
\end{lemma}

\begin{proof}
By~\cite[Lemma~3.4]{chromatic_alpha}, $\Alf_r(\chi)$ and $\Alf_r(\chi|_j)$ are homotopy equivalent to the unions of the closed balls of radius $r$ centered at the points of $A$ and of $A_j$, respectively, and hence, by the nerve theorem~\cite{edelsbrunner2010}, to the corresponding Čech complexes. The homology of the Čech complex of a finite subset of $\R^d$ vanishes in all degrees $q\geq d$~\cite[Section~2.2]{bobrowski2018topology}.

Hence, the domain and codomain diagrams are empty for $q\geq d$.
Moreover, at each $r$, the kernel, image, and cokernel modules are a subspace of $H_q(\Alf_r(\chi|_j))$, a subspace of $H_q(\Alf_r(\chi))$, and a quotient of $H_q(\Alf_r(\chi))$, respectively, so their diagrams are also empty for $q\geq d$.

For every $q$ and $r$, the long exact sequence of the pair $(\Alf_r(\chi),\Alf_r(\chi|_j))$ contains the exact sequence
\[
H_q(\Alf_r(\chi))\longrightarrow H_q(\Alf_r(\chi),\Alf_r(\chi|_j))\longrightarrow H_{q-1}(\Alf_r(\chi|_j)).
\]
If $q\geq d+1$, then $q\geq d$ and $q-1\geq d$, so both outer terms vanish, and hence so does the middle term. Thus, the relative diagram is also empty for $q\geq d+1$.
\end{proof}

\section{Further details for Section 3}
\label{app:bi512}

\paragraph{Exclusion of empty diagrams}. In our implementation, 
we exclude the degree-$d$ domain, codomain, kernel, image, and cokernel diagrams from $B_\chi$ and $SP_\chi$, since they are always empty by \Cref{lem:vanishing}.
This exclusion only rescales all pairwise RMS bottleneck distances by a common factor. Since the three class separability measures in \Cref{sec:results-geometry} are invariant under such rescaling, their values are unchanged.
In the other experiments, the persistence images of these diagrams are always zero vectors, so excluding them only drops coordinates of the feature vectors that are always zero.

\paragraph{Details on Bi-512 and our PCA implementation.}
The twelve morphological classes in Bi-512 are described in \Cref{tab:app:rubric}. 
Its last row gives the chromatic patterns excluded there, whose IDs are listed in our repository.

\begin{table}[tbp]
\centering
\caption{
Morphology descriptions of the twelve classes and the number $n$ of Bi-512 chromatic patterns assigned to each class or excluded. $G$ and $R$ stand for green and red, respectively.
}
\label{tab:app:rubric}
\small
\setlength{\tabcolsep}{5pt}
\renewcommand{\arraystretch}{1.15}
\begin{tabular}{lrp{0.72\linewidth}}
\toprule
Class & $n$ & Morphology\\
\midrule
I & 24 & Points of both colors are scattered.\\
II & 72 & $G$ points form clusters; $R$ points are mostly scattered.\\
III & 72 & $R$ points form clusters; $G$ points are mostly scattered.\\
IV & 261 & $R$ points and $G$ points form separate clusters.\\
V & 260 & Clusters in which $R$ and $G$ points are mixed almost uniformly.\\
VI & 115 & Alternating stripes of $R$ and $G$ points.\\
VII & 82 & Small, point-like clusters of $R$ points, each directly surrounded by $G$ points without gaps.\\
VIII & 184 & Clusters of $G$ points surrounded by $R$ points.\\
IX & 32 & Large clusters of $R$ points, each enclosed by a thin layer of $G$ points.\\
X & 124 & Compact clusters of $R$ points, larger than in class VII, surrounded by $G$ points.\\
XI & 135 & Small, point-like clusters of $R$ points within a hexagonal arrangement of $G$ points, with gaps between $R$ and $G$ points.\\
XII & 87 & A single cluster with a maze-like internal arrangement of $R$ and $G$ points.\\
\midrule
Excluded & 88 & Chromatic patterns that clearly match none of the classes I--XII (e.g., those bearing no resemblance to any class and those combining the morphologies of two or more classes).\\
\bottomrule
\end{tabular}
\end{table}
Following~\cite{bhaskar2023}, in the experiments on Bi-512, we apply PCA once to the feature vector obtained by concatenating the persistence images of all diagrams in $B_\chi$ and $SP_\chi$, respectively, with $20$ principal components per diagram. 
In our implementation, we exclude the degree-$d$ domain, codomain, kernel, image, and cokernel diagrams from $B_\chi$ and $SP_\chi$, since they are always empty by \Cref{lem:vanishing}. Hence, on Bi-512, $B_\chi$ and $SP_\chi$ consist of $6$ and $24$ diagrams, yielding $120$ and $480$ principal components, respectively.

To check whether the improvement from using $SP_\chi$ instead of $B_\chi$ depends on the number of principal components, we additionally repeat the experiments on Bi-512 with equal numbers of components for $B_\chi$ and $SP_\chi$, either $120$ or $480$, and without PCA, keeping all other settings identical to those used for \Cref{tab:levels}.
As shown in \Cref{tab:app:pca-sensitivity}, using $SP_\chi$ instead of $B_\chi$ improves the macro F1 score for both RF and HC-based methods in all four settings. Under the paired bootstrap with Holm adjustment over these eight comparisons (four settings for each of the two methods), all Holm-adjusted $p$-values are at most $0.0042$, below the significance level $0.05$, so all eight improvements are statistically significant. Thus, the improvement from using $SP_\chi$ is robust to the number of principal components within the settings we consider, and it persists even without PCA.

\begin{table}[tbp]
\centering
\caption{Macro F1 scores on Bi-512 under the RF and HC-based methods, with different numbers of principal components and without PCA.
For RF, macro F1 score is reported as mean $\pm$ sample standard deviation over ten RF seeds. For the HC-based method, macro F1 score is computed only once from all $1{,}448$ chromatic patterns.
All eight improvements (four settings for each of the two methods) are statistically significant under the paired bootstrap after Holm adjustment.}
\label{tab:app:pca-sensitivity}
\small
\setlength{\tabcolsep}{3pt}
\renewcommand{\arraystretch}{1.15}
\begin{tabular}{lrrrrrr}
\toprule
\shortstack[l]{Number of principal\\components} & \multicolumn{3}{c}{RF method} & \multicolumn{3}{c}{HC-based method}\\
\cmidrule(lr){2-4}\cmidrule(lr){5-7}
$B_\chi/SP_\chi$ & $B_\chi$ & $SP_\chi$ & $\Delta$ & $B_\chi$ & $SP_\chi$ & $\Delta$\\
\midrule
$120/480$ (\Cref{tab:levels}) & $0.8307\pm0.0032$ & $0.8766\pm0.0021$ & $+0.0460$ & $0.6543$ & $0.7804$ & $+0.1262$\\
$120/120$ & $0.8307\pm0.0032$ & $0.8825\pm0.0028$ & $+0.0518$ & $0.6543$ & $0.7257$ & $+0.0714$\\
$480/480$ & $0.8237\pm0.0052$ & $0.8766\pm0.0021$ & $+0.0529$ & $0.7011$ & $0.7804$ & $+0.0794$\\
No PCA & $0.9130\pm0.0022$ & $0.9303\pm0.0017$ & $+0.0173$ & $0.7011$ & $0.7675$ & $+0.0664$\\
\bottomrule
\end{tabular}
\end{table}

\paragraph{Implementation of the paired bootstrap.
}
\label{app:statistics}

\Cref{tab:app:resampling} lists the resampling units of the paired bootstrap for each experiment.

Note that, with $10{,}000$ resamples, the smallest attainable two-sided $p$-value is $2/10{,}001\approx2.0\times10^{-4}$, and after Holm adjustment across $m$ tests, it is $m$ times this value. These are the smallest attainable values referred to in \Cref{sec:results}.

\begin{table}[tbp]
\centering
\caption{Resampling units in the paired bootstrap; for RF, the seeds are also resampled.}
\label{tab:app:resampling}
\small
\setlength{\tabcolsep}{6pt}
\renewcommand{\arraystretch}{1.15}
\begin{tabular}{lp{0.6\linewidth}}
\toprule
Experiment & Resampling unit\\
\midrule
Bi-512, RF and per-class & Chromatic patterns from the same adhesion parameter setting, within each test fold\\
Bi-512, HC-based  & Chromatic patterns from the same adhesion parameter setting, over all $1{,}448$ chromatic patterns\\
SBU & Ordered actor pair, within each fold\\
ACDC & Patient, within each diagnosis\\
DOCKGROUND & Group of homologous targets, within each fold\\
NTU60-Mutual & Test subject\\
PDBbind v2020 & CASF target cluster ($57$ clusters)\\
SMP/QM9 & Molecule, with its twelve properties kept together\\
\bottomrule
\end{tabular}
\end{table}

\paragraph{Selection of the examples in \Cref{fig:bi512-corrected-examples}.}

As in \Cref{fig:bi512-corrected-examples}, we use \emph{RF proximity}~\cite{breiman2001random} to measure the closeness of two chromatic patterns in selecting the examples. RF proximity is defined through the trees that constitute an RF. Each tree of a trained RF sends the feature vector of a chromatic pattern to one of its leaves, and the RF classifies the pattern based on the leaves reached in its trees. The RF proximity between two chromatic patterns is the fraction of the trees of the RF in which their feature vectors reach the same leaf. Thus, a higher value means that the RF treats the two chromatic patterns more similarly when classifying them. We refer to the RFs trained on the $B_\chi$ and $SP_\chi$ as the RF using $B_\chi$ and the RF using $SP_\chi$, respectively.

All patterns in \Cref{fig:bi512-corrected-examples} are selected by a fixed rule.
For the middle column, we select one pattern from each of classes V, VII, and IX. Specifically, we choose the pattern that RF misclassifies as class IV when using $B_\chi$ but classifies correctly when using $SP_\chi$ for the largest number of the ten RF seeds. If several patterns attain the largest number, we take the most typical one among them, namely the one with the highest mean RF proximity to the others, averaged over the RFs using $B_\chi$ and $SP_\chi$.

Next, we select the patterns in the left and right columns from the training set of the cross-validation fold whose test set contains the pattern in the middle column. For the left column, we take the pattern of class IV with the highest RF proximity to the pattern in the middle column under the RF using $B_\chi$. Similarly, for the right column, we take the pattern of its true class with the highest RF proximity to it under the RF using $SP_\chi$.

\begin{table}[tbp]
\centering
\caption{Details of the real-world benchmarks.}
\label{tab:app:benchmarks}
\footnotesize
\setlength{\tabcolsep}{3pt}
\renewcommand{\arraystretch}{1.15}
\begin{tabular}{p{.17\linewidth}p{.25\linewidth}p{.27\linewidth}p{.24\linewidth}}
\toprule
Benchmark & Points and color labels & Data split & Evaluation metric\\
\midrule
SMP/QM9 & All atoms, including H; colors: the five elements H, C, N, O, and F. & Random split of ATOM3D; $103{,}547/12{,}943/12{,}943$ training/validation/test molecules. & Mean over the twelve properties of the mean absolute error (MAE) divided by the mean absolute deviation (MAD) of the training targets.\\
\midrule[0.3pt]
PDBbind v2020 & Atoms of the protein pocket and the ligand; colors: protein and ligand. & Scoring distribution of PIGNet2; $5{,}046$ training complexes and $266$ native test complexes of CASF. & Pearson $r$ between predicted and true binding affinities over the test complexes.\\
\midrule[0.3pt]
DOCKGROUND & C$\alpha$ atoms of interface residues within a $10$ \AA{} heavy-atom cutoff; colors: the two protein partners. & Four folds, with homologous targets in the same fold; $6{,}605$ docking poses for $61$ targets. & Mean reciprocal rank (MRR) of the highest-ranked near-native pose over targets (zero if none), with poses ranked by the RF probability of the near-native class.\\
\midrule[0.3pt]
SBU & Fifteen joints per actor in each frame; colors: the two actors. & Five folds grouped by ordered actor pair; $282$ clips and $6{,}822$ frames of clean version 2.0. & Frame accuracy averaged over the five test folds.\\
\midrule[0.3pt]
NTU60-Mutual & Twenty-five joints per actor present, at each of $32$ time points sampled per clip; colors: the two actors. & Cross-subject split of classes A050--A060; $7{,}319/3{,}028$ training/test clips. & Clip accuracy over the test clips.\\
\midrule[0.3pt]
ACDC & $512$ surface points per compartment at the end-diastolic (ED) and end-systolic (ES) phases; colors: the right-ventricular (RV) cavity, left-ventricular (LV) myocardium, and LV cavity. & Four folds stratified by diagnosis; $100$ patients of the official training set with manual segmentations. & Patient accuracy over the pooled out-of-fold predictions.\\
\bottomrule
\end{tabular}
\end{table}

\begin{table}[tbp]
\centering
\caption{The $\Delta F_1$ values of the twelve classes in \Cref{tab:perclass}, with their 95\% CIs and unadjusted and Holm-adjusted $p$-values. The 95\% CIs are pointwise, and the CIs and two-sided $p$-values are from 10,000 resamples of the paired bootstrap, with Holm adjustment across the twelve classes.}
\label{tab:app:perclass}
\small
\setlength{\tabcolsep}{5pt}
\renewcommand{\arraystretch}{1.15}
\begin{tabular}{lrrrr}
\toprule
Class & $\Delta F_1$ & 95\% CI & Unadjusted $p$ & Holm-adjusted $p$\\
\midrule
I & $+0.0545$ & $[0.0000, 0.0760]$ & 0.27837 & 1.00000 \\
II & $+0.0006$ & $[0.0000, 0.0050]$ & 1.00000 & 1.00000 \\
III & $+0.0145$ & $[-0.0007, 0.0533]$ & 0.12759 & 0.89311 \\
IV & $+0.0776$ & $[0.0526, 0.1089]$ & 0.00020 & 0.00240 \\
V & $+0.0678$ & $[0.0376, 0.1048]$ & 0.00020 & 0.00240 \\
VI & $+0.0221$ & $[-0.0261, 0.0692]$ & 0.34657 & 1.00000 \\
VII & $+0.0907$ & $[0.0251, 0.1774]$ & 0.00700 & 0.06299 \\
VIII & $+0.0533$ & $[0.0202, 0.0911]$ & 0.00360 & 0.03600 \\
IX & $+0.1255$ & $[0.0018, 0.1863]$ & 0.04720 & 0.37756 \\
X & $+0.0326$ & $[-0.0130, 0.0792]$ & 0.14579 & 0.89311 \\
XI & $-0.0012$ & $[-0.0450, 0.0392]$ & 0.96190 & 1.00000 \\
XII & $+0.0135$ & $[-0.0303, 0.0677]$ & 0.51715 & 1.00000 \\
\bottomrule
\end{tabular}
\end{table}

\paragraph{Validation of six-pack computation.}
\label{app:implementation}
We compute the six-pack using the software packages Chalc and Phimaker.
To check this computation, we recomputed the $24$ diagrams of $SP_\chi$ in our implementation (\Cref{app:vanishing}) for $36$ chromatic patterns of Bi-512, three randomly sampled from each class, with the independent implementation \texttt{chromatic-tda} 1.1.8.
For all these chromatic patterns, the two implementations differ only by numerical error, with bottleneck distances at most $1.87\times10^{-5}$. This indicates that our implementation computes the six-pack correctly.

\paragraph{Selection and details of real-world benchmarks} We selected the six real-world benchmarks of \Cref{sec:results-realworld} before running any experiments on them, based on two criteria: each provides a task with a specified data split and evaluation metric, and its points have natural color labels.
\Cref{tab:app:benchmarks} summarizes their point clouds, color labels, data splits, and evaluation metrics. The source versions, access instructions, exact data splits, and preprocessing scripts are available in our repository.

\paragraph{Running time and memory usage.}
\label{app:cost}

\Cref{tab:cost} reports the running time and memory usage for computing $B_\chi$ and $SP_\chi$.

\begin{table}[tbp]
\centering
\caption{Running time and memory usage for computing $B_\chi$ with GUDHI 3.13.0 and $SP_\chi$ with Chalc and Phimaker, for twenty randomly sampled chromatic patterns per benchmark.
Each computation runs in a single thread on an Apple MacBook Pro (M5 Pro, 24 GiB RAM) and covers the computation of filtrations and diagrams.
Times are median wall-clock times; memory is the maximum peak RSS over the twenty chromatic patterns, in MiB ($2^{20}$ bytes). Mean points is the mean number of points in these point clouds.}
\label{tab:cost}
\small
\setlength{\tabcolsep}{5pt}
\renewcommand{\arraystretch}{1.15}
\begin{tabular}{lrrrrr}
\toprule
& & \multicolumn{2}{c}{Time (s)} & \multicolumn{2}{c}{Memory (MiB)}\\
\cmidrule(lr){3-4}\cmidrule(lr){5-6}
Benchmark & Mean points & $B_\chi$ & $SP_\chi$ & $B_\chi$ & $SP_\chi$\\
\midrule
SMP/QM9 & 17.8 & 0.0007 & 0.0902 & 38.4 & 91.1\\
SBU & 30.0 & 0.0010 & 0.0523 & 38.9 & 93.6\\
NTU60-Mutual & 47.5 & 0.0018 & 0.1090 & 38.7 & 96.0\\
DOCKGROUND & 151.6 & 0.0065 & 0.5016 & 40.3 & 132.9\\
Bi-512 & 200.0 & 0.0018 & 0.0581 & 39.0 & 95.6\\
PDBbind v2020 & 212.1 & 0.0094 & 0.5692 & 40.9 & 159.3\\
ACDC & 1,536.0 & 0.0820 & 17.4444 & 50.6 & 575.5\\
\bottomrule
\end{tabular}
\end{table}

\end{document}